\documentclass[amsmath,twocolumn,twocolappendix]{aastex701}

\newcommand{\mj}{M_{\rm J}}

\newcommand{\gaia}{\textit{Gaia}}

\begin{document}

\title{Inner--Outer Orbital Alignment from \textit{Gaia} DR4:\\
Only Hot Singles Show Large Mutual Inclinations with Cold Jupiters}

\correspondingauthor{Songhu Wang}

\author[orcid=0000-0002-3401-7463]{Yuan-Zhe Dai}
\affiliation{Department of Astronomy, Indiana University, Bloomington, IN 47405, USA}
\email{yd19@iu.edu}

\author[orcid=0000-0002-7846-6981]{Songhu Wang}
\affiliation{Department of Astronomy, Indiana University, Bloomington, IN 47405, USA}
\email[show]{sw121@iu.edu}

\author[orcid=0000-0001-8308-0808]{Gongjie Li}
\affiliation{School of Physics, Georgia Institute of Technology, Atlanta, GA 30332, USA}
\email{gongjie.li@physics.gatech.edu}

\begin{abstract}
We use \textit{Gaia} DR4 epoch astrometry, combined with radial-velocity measurements where available, to constrain inner--outer orbital alignment in
 21 systems with confirmed transiting inner planets. Within this sample, large mutual inclinations relative to
their cold-Jupiter companions are detected \textit{only} among
\textit{hot singles} (short-period planets that are not part of compact multiplanet systems), while warm planets and compact multiplanet systems are consistent with coplanarity with their outer companions, mirroring the broad pattern found in stellar-obliquity studies. More strikingly, these mutually inclined hot singles and spin--orbit-misaligned planets are confined to the same narrow range of delivery pericenters --- $2.2$--$4.1$ tidal radii --- consistent with an inner limit set by tidal disruption of gas giants with dense cores and an outer limit set by efficient delivery through dynamical tides. The recurrence of both characteristic boundaries of high-eccentricity migration in two distinct geometric observables provides strong evidence that the mutually inclined and spin--orbit-misaligned populations share a common high-\textit{e} origin.  

\end{abstract}



\section{Introduction}

The major planets of the Solar System orbit close to the ecliptic plane and are generally aligned with the Sun's equator. This\textit{ zeroth-order} geometric regularity helped motivate the nebular hypothesis of planet formation in a common rotating disk.

Compact multiplanet systems discovered by \textit{Kepler}
are similarly flat, with typical mutual inclinations of only
a few degrees \citep{FabryckyEtAl2014}.
The overabundance of single-transiting planets in the \textit{Kepler} sample
\citep{Lissauer2011}, however, suggests that
such flatness is not guaranteed across the full \textit{Kepler}
small-planet population \citep{ZhuWu2018, HeEtAl2020, MillhollandEtAl2021,ZhuDong2021}.

Measured spin--orbit misalignments also raise the question of whether the Solar System's orbital coplanarity is \textit{typical} of planetary systems (see reviews by \citealt{WinnFabrycky2015, Triaud2018, AlbrechtEtAl2022}). A central question about the origin of large stellar obliquities is whether inner and outer planets remain coplanar, with their common plane primordially or universally tilted relative to the stellar spin \citep{BateLodatoPringle2010, FoucartLai2011, LaiFoucartLin2011,ThiesEtAl2011, Batygin2012, RogersLinLau2012, HuberEtAl2013,FieldingEtAl2015, matsakos2017, Bate2018, KuffmeierEtAl2021, RomanovaEtAl2021}, or whether stellar obliquity traces large mutual inclinations between inner and outer planets, particularly for the minority of planets that have undergone high-eccentricity migration \citep{WeidenschillingMarzari1996, RasioFord1996, WuMurray2003, FabryckyTremaine2007, FordRasio2008, NagasawaIdaBessho2008, WuLithwick2011, NaozEtAl2011, BeaugeNesvorny2012,LiEtAl2014,Petrovich2015CHEM, Naoz2016, TeyssandierLaiVick2019}.

Outer giant companions frequently coexist with close-in
planets \citep{Knutson2014, BryanEtAl2016, ZhuWu2018, Bryan2019, HermanZhuWu2019, RosenthalEtAl2022,BryanLee2024, Zhu2024, VanZandtEtAl2025,LiuEtAl2026}. These companions play a critical dynamical role: they can
\textit{perturb} inner planetary systems \citep{LaiPu2017, BeckerAdams2017,Hansen2017,GratiaFabrycky2017,HuangEtAl2017,Mustill2017,PuLai2018, DenhamEtAl2019,PuLai2021,HeWeiss2023}
and \textit{deliver} planets to short-period orbits through
high-eccentricity migration \citep{RasioFord1996, WeidenschillingMarzari1996,FordRasio2008,ChatterjeeEtAl2008, NagasawaIdaBessho2008, NagasawaIda2011, NaozEtAl2011, WuLithwick2011, BeaugeNesvorny2012, LiEtAl2014, Petrovich2015CHEM,PetrovichTremaine2016, TeyssandierLaiVick2019}.
These dynamical models generally make specific, testable
predictions for inner--outer mutual inclinations \citep{TeyssandierEtAl2013,Petrovich2015, PetrovichTremaine2016, TeyssandierLaiVick2019, PuLai2021}.

Despite their importance, individual measurements of
inner--outer mutual inclinations \textit{remain} scarce
(e.g., $\pi$~Men: \citealt{Xuan2020,DeRosaEtAl2020};
HAT-P-11: \citealt{AnEtAl2025};
HD~73344: \citealt{ZhangEtAl2025};
HD~118203: \citealt{ZhangEtAl2024}).
Population studies favor low mutual inclinations between
inner super-Earths and outer cold Jupiters,
with evidence for smaller inclinations at higher transit
multiplicity \citep{Masuda2020}, and astrometric
constraints likewise disfavor isotropic orbital orientations
\citep{XiaoEtAl2026}.
These results establish a tendency toward coplanarity, but
it remains unclear \textit{which} inner planet populations exhibit
large mutual inclinations and \textit{what} dynamical processes
produce them.

Here we use \textit{Gaia} DR4 epoch astrometry, combined with radial-velocity (RV) measurements where available, to constrain inner--outer orbital alignment in
 21 systems with confirmed transiting inner planets. Combining the transit-derived inclinations of the inner planets with the astrometric inclinations of their outer companions yields system-by-system lower bounds on mutual inclination ($\Phi_{\min}$) and population-level constraints on inner--outer orbital alignment. 
 Within this sample, large mutual inclinations relative to their cold-Jupiter companions are detected \textit{only} among \textit{hot singles} (short-period planets that are not part of compact multiplanet systems), while warm planets and compact multiplanet systems are consistent with coplanarity with their outer companions, mirroring the broad pattern found in stellar-obliquity studies. More strikingly, these mutually inclined hot singles and spin--orbit-misaligned planets are confined to the same narrow range of delivery pericenters --- $2.2$--$4.1$ tidal radii --- consistent with an inner limit set by tidal disruption of gas giants with dense cores and an outer limit set by efficient delivery through dynamical tides. The recurrence of both characteristic boundaries of high-eccentricity migration in two distinct geometric observables provides strong evidence that the mutually inclined and spin--orbit-misaligned populations share a common high-\textit{e} origin.  
 
\section{Sample Selection and Orbital Solutions} \label{sec:sample}

\subsection{Astrometric and Radial-Velocity Data} \label{sec:data}

The transit light curve constrains the inclination of the inner orbit. \gaia\ astrometry for outer companions can measure their orbital inclinations. Together, these measurements yield a lower bound on the mutual inclination between the two orbits. We start with 3,669 hosts with at least one confirmed transiting planet listed in the NASA Exoplanet Archive
Planetary Systems Composite Parameters table
\citep{Christiansen2025}.

Among the 3,669 systems, 3,665 have \gaia\ DR4
epoch astrometry \citep{Hernandez2026}.
After clipping outliers, we averaged the CCD positions within
each field-of-view transit into a single position.
We required at least 20 such transits per system so that
the orbit search is not driven by sparsely sampled sources.
This filter leaves 3,664 hosts, with a median of
82 transits over 63 months.

When the outer companion's orbital period is comparable to
or longer than the 5.5-yr \gaia\ DR4 baseline, the astrometry
samples only part of its orbit.
The curved arc can be absorbed into the fitted
proper motion, while different orbital solutions can reproduce
the remaining curvature. The period, orbital phase, and inclination are therefore
degenerate and poorly constrained \citep{Casertano2008}. Radial-velocity data spanning a longer baseline help constrain the period and phase, allowing the astrometry to better determine the orbital inclination in a joint analysis \citep{Kanodia2026}.

Of the 3,664 hosts, 405 have at least 15 RVs spanning at least 1.5~yr, which we refer to as sufficient RV coverage.
Among the 3,664 transiting-planet systems with sufficient astrometric coverage, 867 have public radial-velocity measurements. We compiled 70,081 RVs for these 867 hosts, drawing on the DACE archive
\citep{Buchschacher2015}, the NEID archive, the NASA Exoplanet Archive, ExoFOP \citep{Christiansen2025}, and published RV surveys and data releases \citep{Marcy2014,Knutson2014,Butler2017,Bryan2019,Mills2019,Trifonov2020,Rosenthal2021,Teske2021,Ribas2023,Bonomo2023,VanZandt2023,Polanski2024,Weiss2024,Howard2025}.
and published time series for individual systems \citep[e.g.,][]{Brahm2018,Triaud2017,Jordan2020,Sedaghati2023,Dalba2024,Maciejewski2024,Heidari2025,Ranshaw2026}.
Of the 867 hosts, 405 have at least 15 RVs spanning at least 1.5~yr, which we consider sufficient RV coverage.

The RV measurements for these systems were obtained with the following spectrographs: HIRES on Keck~I \citep{Vogt1994}; the Hamilton spectrograph \citep{Vogt1987} and the Levy spectrograph of the Automated Planet Finder \citep{Vogt2014,Radovan2014} at Lick Observatory; NEID on WIYN \citep{Schwab2016}; the High Resolution Spectrograph of the Hobby--Eberly Telescope \citep{Tull1998}; ELODIE \citep{Baranne1996} and SOPHIE \citep{Perruchot2008,Bouchy2013} at the Observatoire de Haute-Provence; HARPS-N on the Telescopio Nazionale Galileo \citep{Cosentino2012}; CORALIE \citep{Queloz2000,Segransan2010}, HARPS \citep{Mayor2003,LoCurto2015}, and FEROS \citep{Kaufer1999} at La Silla Observatory; ESPRESSO on the Very Large Telescope \citep{Pepe2021}; CHIRON \citep{Tokovinin2013}; MINERVA-Australis \citep{Addison2019}; and NRES \citep{Siverd2018}.

\subsection{Screening for Stellar Companions} \label{sec:binary}

Stellar companions can complicate our comparison of inner--outer mutual inclinations across planetary
architectures, both dynamically and observationally. Even a mildly inclined stellar companion can drive differential
nodal precession of the two planetary orbits, increasing their
mutual inclination when the planets are weakly coupled \citep{Takeda2008}. A more inclined companion
($\gtrsim 40^\circ$) can induce eccentricity and inclination
oscillations through the von Zeipel--Lidov--Kozai mechanism,
while an eccentric companion can drive additional secular
excitation through octupole-order effects
\citep[see][for a review]{Naoz2016}. The resulting increase
in planet--planet mutual inclination can, in turn, excite
the inner planet's eccentricity and enable tidal migration,
potentially producing a hot or warm Jupiter \citep{WuMurray2003, Takeda2008}, or break the inner compact multiplanet companions \citep{Gu2026}. Observationally, stellar companions can also affect the interpretation
of \gaia\ astrometry. A partially resolved neighbor can shift the measured position as a function of scan angle, introducing a
spurious periodic signal \citep{Fabricius2021,Holl2023scan,Arenou2026}.
Light from an unresolved companion can reduce the
photocenter's orbital motion, allowing a stellar binary to mimic a substellar companion \citep{Penoyre2020,Shahaf2019, Winn2022,Marcussen2023,Stefansson2025}. Moreover, recent studies find different stellar-obliquity
distributions in systems with and without stellar companions \citep{WangWangOng2026}. We therefore restrict our sample to systems without known stellar companions to enable a consistent comparison with stellar obliquities, as discussed in Section~\ref{sec:4.1}.

We first excluded systems with spectroscopic or eclipsing
binary solutions in the DR3 non-single-star tables
\citep{GaiaArenou2023,Gosset2025}, as well as hosts belonging
to EDR3 wide-binary pairs with a chance-alignment statistic
$\mathcal{R}<0.1$ \citep{ElBadry2021}.

These catalogues can miss close binaries that \gaia\ does not
resolve into separate sources.
For orbital analyses based on astrometry alone, without
an independent RV check, we excluded sources for which
\gaia\ detected more than one brightness peak in at least
10\% of the successfully processed CCD windows.
We also excluded sources whose single-star image-fit quality
varied strongly with scan direction, using a threshold of
0.1 for the amplitude of this variation in the logarithm
of the reduced $\chi^2$
\citep{Arenou2026,Halbwachs2023}.
We further rejected candidates when the host lay more than
0.4~mag above the empirical main sequence and an unresolved
stellar pair capable of reproducing the fitted astrometric
signal would be at least 0.3~mag brighter than a single star.

\subsection{Searching for Outer Companions}
\label{sec:search}

The stellar-multiplicity checks leave 3,313 hosts, of which 339 have at least 15 RVs spanning at least 1.5\,yr. We performed an astrometry-only search for all of them, and an additional joint astrometry--RV search for those with this RV coverage. The joint search combines the two complementary signals and is sensitive to outer companions that either method alone may miss. In both searches we fit the data with and without a companion and ask whether the companion improves the fit by more than chance allows. The searches only identify candidates; the final orbital parameters come from the fits of Section~\ref{sec:fitA}.

\paragraph{Models.}
Without a companion, the astrometry is described by five parameters: the position of the host at the reference epoch, its proper motion, and its parallax. The RVs are described by a constant offset for each data set and a sinusoid at the period of each known inner planet. With a companion, we add a Keplerian orbit with period $P$, eccentricity $e$, and time of periastron $T_{\rm p}$. For given $(P,e,T_{\rm p})$, the remaining orbital parameters are linear coefficients: four Thiele--Innes constants for the orbit on the sky \citep{Halbwachs2023} and two coefficients for the motion along the line of sight.

\paragraph{Periodogram.}
The goodness of fit has many local minima in period, so we evaluate the companion model on a grid of trial periods, which gives a periodogram of the improvement in $\chi^2$. At each period we try eccentricities of 0, 0.3, 0.6, and 0.85 and twelve evenly spaced values of $T_{\rm p}$, and solve the linear coefficients by weighted least squares. We then refine the three best solutions separated by more than 5\% in period. We measure the improvement of each type of data $d$ (astrometry or RVs) at the best orbit,
\begin{equation}
\begin{aligned}
\Delta\chi^2_d
&= \chi^2_{d,0}-\chi^2_d(\hat P,\hat e,\hat T_{\rm p}), \\
(\hat P,\hat e,\hat T_{\rm p})
&= \operatorname*{arg\,min}_{P,e,T_{\rm p}}
   \sum_d \chi^2_d(P,e,T_{\rm p}).
\end{aligned}
\label{eq:dchi2}
\end{equation}
where $\chi^2_{d,0}$ is the fit without a companion and the sum runs over the data used in the search. In both searches the formal astrometric errors are scaled by a magnitude-dependent factor.

\paragraph{Astrometry-only search.}
We search over periods from 18~d to $1.5T_{\rm ast}$, where $T_{\rm ast}$ is the time span of the usable \gaia\ observations. A host is a candidate if the best orbit meets three conditions. First, $\Delta\chi^2_{\rm ast}>39.5$; we set this threshold with 6,000 noise-only simulations so that fewer than 0.5 false detections are expected in the whole sample. Second, the orbit must also lower $\chi^2$ by more than 20 relative to a model with constant acceleration: a companion on an orbit much longer than the data bends the path of the star without tracing an orbit, and this condition rejects such cases. Third, $e<0.93$, because near-parabolic solutions are how the fit accommodates one or two discrepant measurements. These conditions give 293 candidates. We keep the 24 with periods of 1--5~yr: the lower limit avoids short-period signals introduced by the \gaia\ scanning law, and the upper limit retains orbits that are completed within the span of the astrometry.

\paragraph{Joint astrometry--RV search.}
Traditional RV surveys often span several times the time span of the astrometry and can reveal companions whose orbits \gaia\ does not complete. For hosts with both RV and astrometric data, we fit a single orbit, with common $P$, $e$, and $T_{\rm p}$, to both, over periods from 100~d to $\min(1.5T_{\rm all},4T_{\rm ast})$, where $T_{\rm all}$ is the time span of the combined observations.

A strong signal in one type of data can make the combined fit look good even when the other shows nothing. We therefore require the improvement in each, from Equation~(\ref{eq:dchi2}), to be significant: $\Delta\chi^2_{\rm ast}>24.3$ and $\Delta\chi^2_{\rm RV}>64.5$. Each threshold is the 95th percentile of a control search. For the astrometric threshold, we paired the RVs of each host with the astrometry of a matched field star that shows no signal. For the RV threshold, we shuffled the velocities in time within each RV data set and kept the astrometry of the host. The joint search yields 25 candidates.

Together the two searches identify 42 candidate systems, 24 from the astrometry alone and 25 from the joint search, with seven found by both.

\begin{figure*}[t]
\centering
\includegraphics[width=0.78\textwidth]{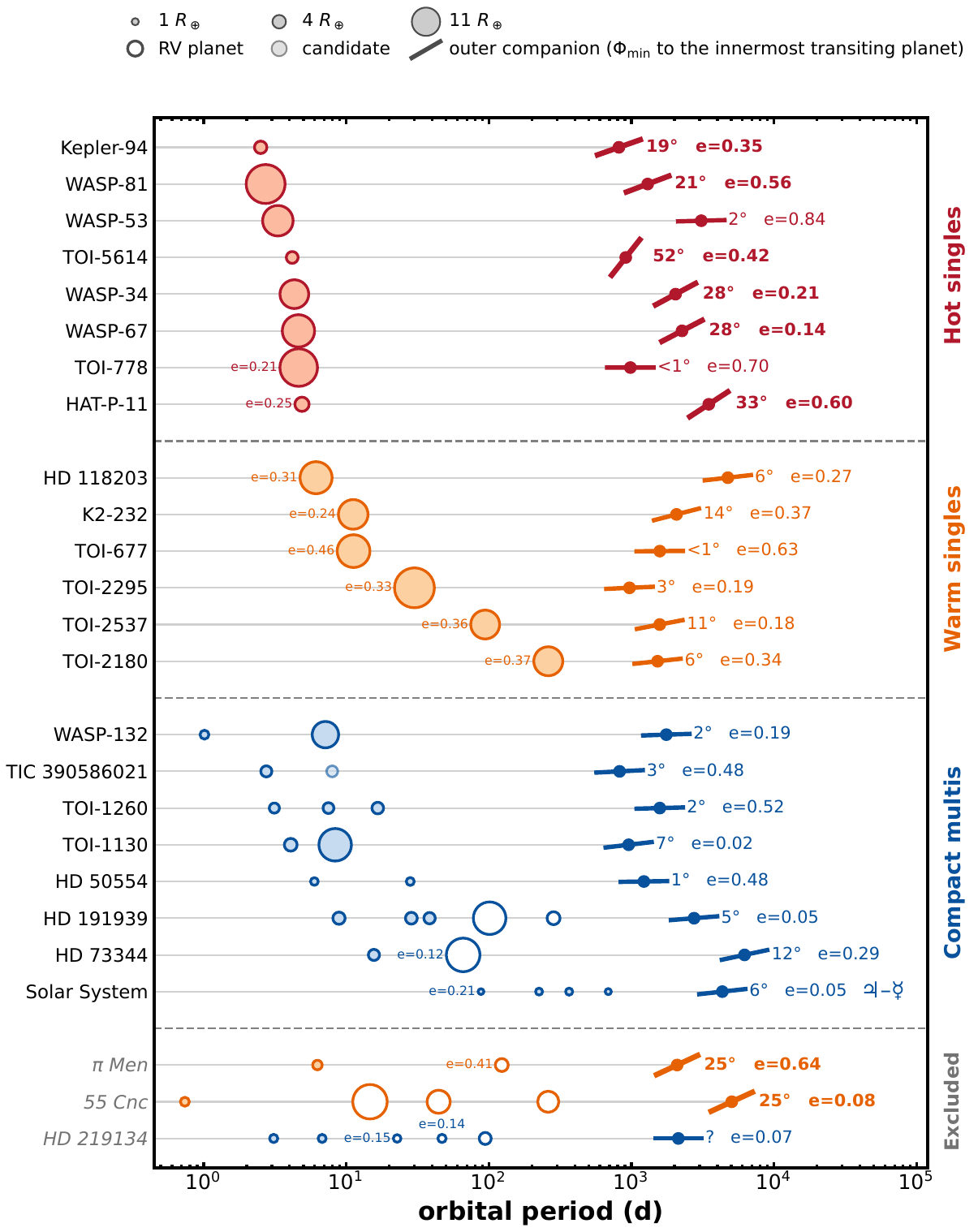}
\caption{
Orbital architectures of our 21-system statistical sample,
grouped into hot singles (red), warm singles (orange),
and compact multis (blue).
Symbol sizes scale with planet radius; open and faded
symbols denote nontransiting RV planets and transit
candidates, respectively.
Outer-companion bars mark orbital periods and are tilted
by $\Phi_{\min}$ (Equation~\ref{eq:psimin}), the minimum mutual inclination relative
to the innermost transiting planet.
The Solar System and three excluded bright systems are
shown for comparison; Jupiter's bar represents its true
$6.3^\circ$ mutual inclination with Mercury.
Large mutual inclinations ($\Phi_{\min}>15^\circ$;
bold labels) occur only among hot singles in this sample.
}
\label{fig:arch}
\end{figure*}

\subsection{Orbit Fits and the Final Sample}
\label{sec:fitA}
We fit each of the 42 candidates with Octofitter v9.1.0 \citep{Thompson2023}, a Bayesian orbit-fitting package. Unlike the searches, these fits describe the orbit by its physical elements, so that in a joint fit a single orbit predicts both the motion on the sky and the RVs. The RVs constrain the star's orbital motion along the line
of sight, while astrometry measures its motion on the sky. Together, they determine the orbital inclination and the companion's true mass. With astrometry alone, both follow from the shape and size of the orbit on the sky.
\paragraph{Orbit model.}
We assume that the companion contributes negligible light, so that the photocenter follows the host star. The model projects the position of the host onto each \gaia\ scan direction, with a fitted noise term added in quadrature to the formal astrometric errors. The joint fits include each known inner planet as a Keplerian orbit, and a velocity offset and noise term for each RV data set. For the outer companion we adopt log-uniform priors over 100--15,000~d in period and 0.1--300\,$\mj$ in mass, a uniform prior over $0\le e\le0.95$, and isotropic orientations. For HD~73344, we restrict $P_{\rm out}>1000$~d to isolate the outer orbit from shorter-period RV signals.
\paragraph{Posterior sampling.}
We sample the posterior with non-reversible parallel tempering in Pigeons \citep{Surjanovic2023}, which moves between distinct families of orbital solutions. All adopted fits are converged in the inclination of the outer orbit (split-chain $\widehat R<1.03$). 

\begin{figure*}[t]
\centering
\includegraphics[width=0.92\textwidth]{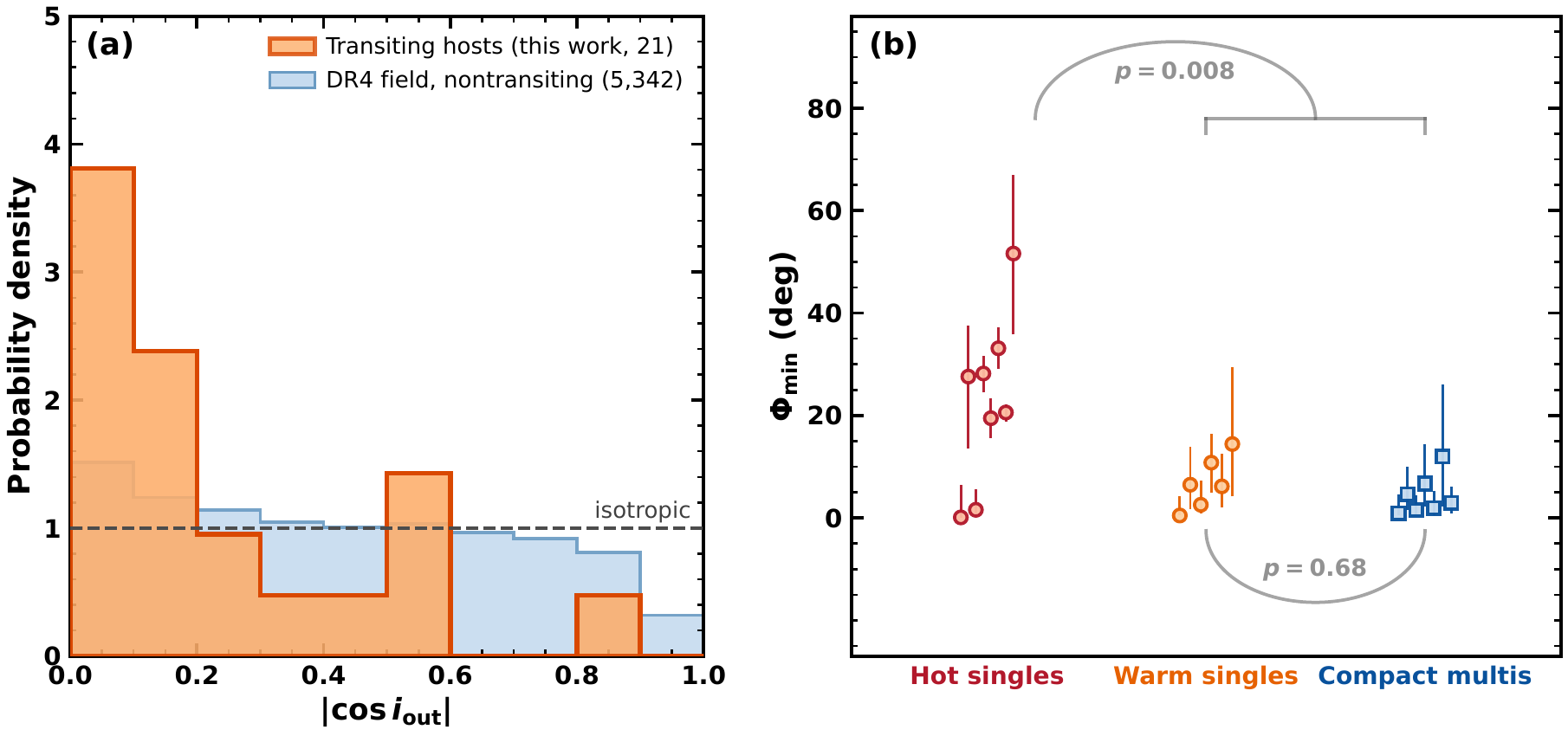}
\caption{
\textit{Left (a):} Distributions of $|\cos i_{\rm out}|$
for our sample and the nontransiting \textit{Gaia} DR4
field comparison.
The dashed line shows the isotropic expectation.
The edge-on excess indicates preferential inner--outer
alignment, with hot singles extending farther from edge-on.
\textit{Right (b):} $\Phi_{\min}$ for hot singles,
warm singles, and compact multis.
Anderson--Darling permutation $p$ values are shown
for the indicated group comparisons.
Large mutual inclinations are confined to hot singles, whose $\Phi_{\min}$ distribution differs significantly
from that of the other two groups combined.
}
\label{fig:cosi}
\end{figure*}

\paragraph{Acceptance criteria.}
A fit enters the sample only if it describes a substellar companion on an orbit that the data determine. For all fits, we require a posterior-median companion mass below $80\,\mj$, near the hydrogen-burning limit \citep{Chabrier2023}.
For joint fits, the orbit must account for the astrometry and be closed by the data. We require an astrometric unit-weight error (UWE) of at most 1.30, computed from a separate fit of the astrometry in which the orbit is fixed by the RVs and only its inclination and node are free. This removes the four candidates with $G<6$ ($\pi$~Men, 55~Cnc, HD~219134, and HD~136352), for which the \gaia\ errors are underestimated by more than our scaling corrects, and two others (GJ~436 and TOI-1736). We also require $P_{\rm out}$ to be shorter than the time span of the RVs or than $1.5T_{\rm ast}$, which excludes HD~88986. Of the 25 joint candidates, 17 remain.
For astrometry-only fits, no RVs fix the period or test the assumption of a dark companion, so the criteria are stricter. At least 70\% of the posterior period draws must lie within 10\% of their median, and the median within 10\% of the period found in the search. The host must not be flagged as a possible unresolved pair by the image-based criteria of Section~\ref{sec:binary}, and any existing RVs must not contradict the astrometric period, which excludes TOI-969. Of the 24 astrometry-only candidates, 8 remain; four of them (TOI-2537, TOI-1130, WASP-81, and Kepler-94) also have accepted joint fits, which we adopt.
The final sample contains 21 hosts, 17 with joint fits and 4 with astrometry-only fits.

\section{Large Mutual Inclinations Are Confined to Hot Singles} \label{sec:results}

Transit photometry alone does not determine the orientation of the transit chord on the sky. 
Thus, $\Delta\Omega$, the difference in the longitudes
of the ascending nodes of the inner transiting planet
and the outer astrometric companion remains unknown.  
We characterize the inner--outer orbital
tilt using the minimum mutual inclination $\Phi_{\min}$,
a lower bound on the true mutual inclination $\Phi$:
\begin{equation}
\Phi_{\min} =
\min\bigl(|i_{\rm out}-i_{\rm in}|,\,
|i_{\rm out}-(180^\circ-i_{\rm in})|\bigr).
\label{eq:psimin}
\end{equation}
For fixed inclinations, $\Phi$ is smallest when
$\Delta\Omega=0$, giving $|i_{\rm out}-i_{\rm in}|$.
Because transit photometry cannot distinguish $i_{\rm in}$
from $180^\circ-i_{\rm in}$, we take the smaller of
the two possible values.

We show the resulting $\Phi_{\min}$ values between the
innermost transiting planet and the outer astrometric
companion in each system alongside the orbital architectures
of our statistical sample in Figure~\ref{fig:arch}.

\textbf{Transiting planets with $P<5$~d that are not part of
compact multiplanet systems, which we refer to as
\textit{hot singles}, exhibit larger minimum mutual
inclinations with their outer cold-Jupiter companions
than their longer-period counterparts (\textit{warm singles})
and planets in compact multiplanet systems
(\textit{compact multis}).}
Here, ``single'' means that the transiting planet is not
part of a compact inner configuration, not that it lacks
additional companions; each system contains an outer
astrometric companion.

Figure~2 (a) further illustrates these distributions.
Since transiting planets have $i_{\rm in}\simeq90^\circ$,
$\cos i_{\rm out}\simeq\sin\Phi_{\min}$ after folding
$i_{\rm out}$ into $0^\circ$--$90^\circ$.
Thus, $|\cos i_{\rm out}|$ measures the departure of the outer
orbit from edge-on and serves as a useful proxy for $\Phi_{\min}$.

Eleven of the thirteen warm singles and compact multis have
$|\cos i_{\rm out}|$ values between 0 and 0.2, indicating
nearly edge-on outer orbits. The full sample therefore shows a significant excess of nearly edge-on
outer orbits relative to both the isotropic expectation
(Anderson--Darling test, $p=1.5\times10^{-5}$)
and the nontransiting \gaia\ DR4 comparison sample
($p=0.0015$; selected with $P>100$~d, $M<80\,\mj$,
and $a_0/\sigma_{a_0}\geq5$; \citealt{Arenou2026}).
This preference for low mutual inclinations agrees with
previous population studies \citep{Masuda2020,XiaoEtAl2026}.

In contrast, hot singles span a broader range of
$\cos i_{\rm out}$, with a distribution that does not
differ significantly from either the isotropic expectation
or the nontransiting comparison sample
(Anderson--Darling tests, $p=0.55$ and $0.82$, respectively).

All in all, as shown in Figure~\ref{fig:cosi}(b), hot singles exhibit
a broader distribution of $\Phi_{\min}$ that differs
significantly from those of warm singles and compact multis,
both separately and combined. In contrast, the difference between warm singles and
compact multis is not statistically significant.

\begin{figure*}[t]
\centering
\includegraphics[width=\textwidth]{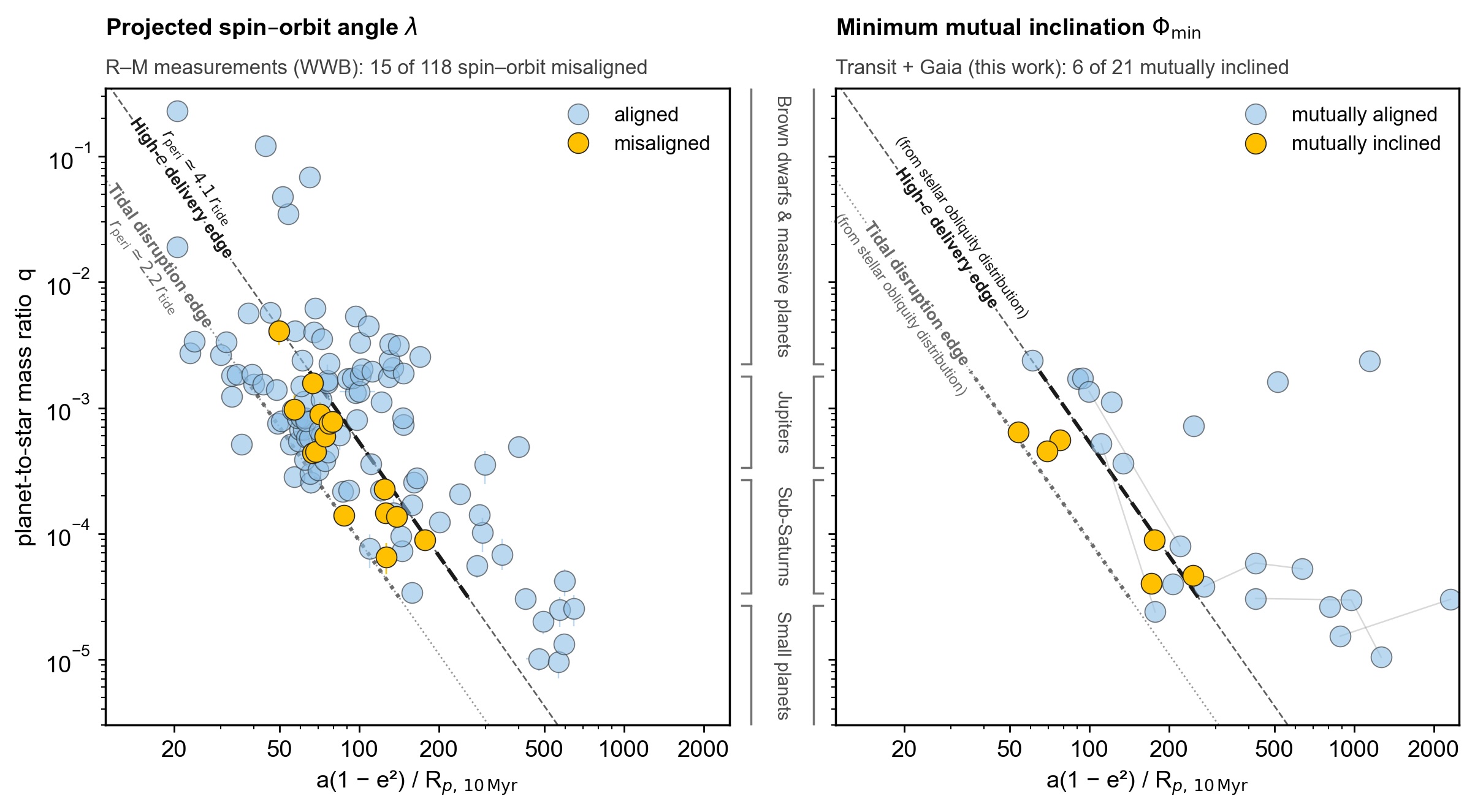}
\caption{
Comparison of the spin--orbit (left) and mutual-inclination
(right) samples in planet-to-star mass ratio versus
$a(1-e^2)/R_p$.
Orange points indicate detected misalignment; blue points
are consistent with alignment.
For gas giants, both panels adopt the same $10$~Myr
hot-start radii \citep{MullerHelled2021}.
We fit the outer (dashed) and inner (dotted) boundaries
of the spin--orbit-misaligned population, which is detected
only in the sub-Saturn and Jupiter mass regimes within
this sample.
These boundaries correspond to delivery pericenters of
approximately $4.1$ and $2.2$ tidal radii, respectively.
Without refitting either edge, the same two boundaries,
copied unchanged from the obliquity sample, meticulously
delimit the mutually inclined population.
}
\label{fig:xq}
\end{figure*}

\section{Discussion} \label{sec:discussion}

\subsection{A High-e Origin for Large Inclinations}\label{sec:4.1}

The central result of this work is that large mutual inclinations relative to their cold-Jupiter companions are detected \textit{only} among \textit{hot singles} (short-period planets that are not part of compact multiplanet systems). More strikingly, these mutually inclined hot singles and spin-orbit-misaligned planets are confined to the same narrow range of delivery pericenters --- $2.2$--$4.1$ tidal radii --- consistent with an inner limit set by tidal disruption of gas giants with dense cores  \citep{FanLiu2026} and an outer limit set by efficient delivery through dynamical tides \citep{Wu2018, VickEtAl2019}.

Figure~\ref{fig:xq} compares the two populations by plotting
$M_p/M_\star$ against $a(1-e^2)/R_p$.
For high-eccentricity migration at nearly constant orbital angular momentum, $a(1-e^2)\simeq2r_{\rm peri,init}$, so the horizontal coordinate traces twice the delivery pericenter in units of planetary radius.
For gas giants, we adopt radii at $10$~Myr from the hot-start evolution tracks of \citep{MullerHelled2021}, using this as a fiducial epoch for early delivery. The same radius prescription is applied to both populations. We note that planets may migrate later in their lifetimes, following dynamical instability and eccentricity excitation after disk dispersal, at ages well beyond $10$~Myr. However, tidal heating can inflate these planets and enhance tidal effects \citep{LuEtAl2025, Gao26}. We therefore use the larger radii at early epochs as a proxy for tidally inflated planets in the figure.
For planets without measured masses, we estimate their masses from their observed radii using the mass--radius relation of \citep{ChenKipping2017}.

The spin--orbit-misaligned planets around single stars occupy a narrow band
bounded by approximately constant multiples of the tidal
radius, $r_{\rm tide}=R_p(M_p/M_\star)^{-1/3}$.
The outer boundary is
$a(1-e^2)=8.1^{+0.5}_{-0.3}\,r_{\rm tide}$;
allowing the mass exponent to vary gives $-0.34\pm0.05$, remarkably close to the $-1/3$ exponent of the tidal-radius scaling.
The inner boundary lies at
$a(1-e^2)\simeq4.5\,r_{\rm tide}$;
a free fit gives an exponent of $-0.27^{+0.17}_{-0.12}$,
consistent with $-1/3$ but more loosely constrained.
These two boundaries enclose the spin--orbit-misaligned
population on both sides.

Remarkably, the mutually inclined systems follow nearly
the same band when both boundaries are copied directly
from the obliquity sample.
The contrast across the outer boundary is apparent in both
populations: 15 of 64 planets inside it are spin--orbit
misaligned, compared with none of 54 beyond it. This is the previously reported spin--orbit alignment of warm Jupiters and warm sub-Saturns orbiting single stars, recast in terms of the tidal-delivery boundary \citep{RiceEtAl2022,WangEtAl2024,EspinozaRetamalZhuPetrovich2023,WangWang2026}.
For mutual inclination, five of eight systems inside the
boundary are mutually inclined, compared with one of fifteen beyond
it (Fisher exact $p=0.004$).
The sole mutually misaligned system beyond the boundary, TOI-5614~b,
lies only approximately $9\%$ outside it and has an uncertain
mass inferred from its radius.

These two boundaries have a natural interpretation in
high-eccentricity migration: a planet must remain far enough
from its host star to avoid destructive tidal mass loss,
yet pass close enough for efficient tidal energy loss. The inner boundary corresponds to a delivery pericenter of
$2.2\,r_{\rm tide}$, inside the $\sim2.7\,r_{\rm tide}$ exclusion zone found in coreless giant-planet simulations \citep{GuillochonEtAl2011}, but compatible with survival at smaller pericenters when dense cores are included \citep{FanLiu2026}.

The outer boundary corresponds to a delivery pericenter of $4.1\,r_{\rm tide}$, remarkably consistent with the onset of chaotic (diffusive) dynamical tides in gas-giant models \citep{Wu2018, VickEtAl2019}. In an equilibrium-tide circularization model parameterized by an effective $Q'_p$, the outer-boundary slope can also
be reproduced with $Q'_p\propto(M_p/M_\star)^{7/6}$.
Idealized viscous equilibrium tides give $Q'_p\propto M_p$
for comparable radii, forcing frequencies, and effective
viscosities, making the required dependence plausible
but model dependent \citep{Ogilvie2014}. 
We mildly favor dynamical tides on grounds of simplicity,
because the outer slope follows naturally without imposing
a mass dependence on $Q'_p$.

The inner and outer boundaries established from stellar
obliquities, each at a fixed multiple of the tidal radius,
closely trace the limits of the mutually inclined population
without refitting either edge. The agreement provides compelling evidence that these populations share a common high-\textit{e}origin.

\subsection{Evidence of Tidal Realignment}
At face value, mutual inclination and stellar obliquity follow
the same pattern: Both mutual and spin--orbit misalignments are detected \textit{only} among hot singles, and both misaligned populations occupy the same narrow range of delivery pericenters bounded by tidal disruption and efficient delivery by dynamical tides. Where both angles are measured, their alignment classifications agree: of the five systems with an obliquity measurement, HAT-P-11~b is misaligned in both \citep{WinnEtAl2010HATP11,Bourrier2023}, while WASP-53~b \citep{Triaud2017}, HD~118203~b \citep{ZhangEtAl2024}, K2-232~b \citep{Wang2021K2232}, and TOI-1130~c \citep{Knudstrup2024} are consistent with alignment in both. The interesting cases are those where they should not agree.

\begin{figure}[t]
\centering
\includegraphics[width=\columnwidth]{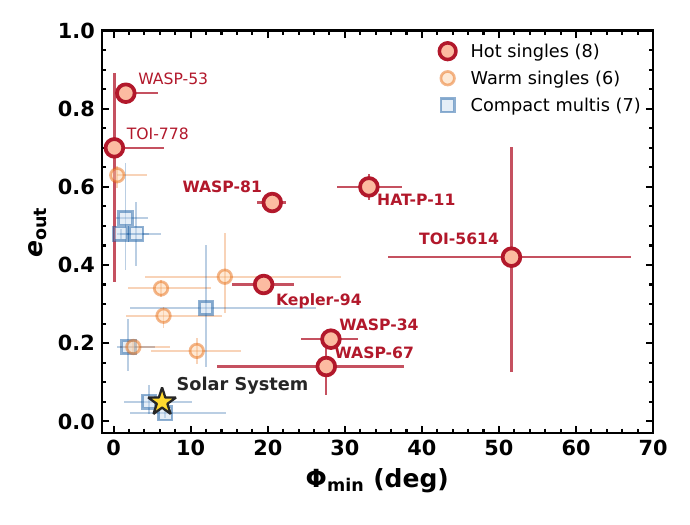} \caption{
Outer-companion eccentricity versus minimum mutual
inclination $\Phi_{\min}$ for our 21-system statistical
sample. Outer giants in warm-Jupiter  and compact multiplanet systems can have
substantial eccentricities while remaining consistent
with low mutual inclinations. The star marks Jupiter at its true mutual inclination
with Mercury, illustrating the Solar System's dynamically
quiet combination of low eccentricity and low inclination.
}
\label{fig:ecc}
\end{figure}

Hot Jupiters around cool stars are almost uniformly spin--orbit aligned in the single-star sample \citep{Schlaufman2010, WinnEtAl2010, AlbrechtEtAl2012, WangWangOng2026}. Yet three of the four single hot Jupiters with hosts cooler than $6000$~K --- WASP-81~b, WASP-34~b, and WASP-67~b --- have outer companions with $\Phi_{\min}=21^\circ$--$28^\circ$. This contrast provides evidence that the low obliquities of cool-star hot Jupiters result from tidal realignment \citep{AlbrechtEtAl2012,Lai2012,LiWinn2016,ZanazziDewberryChiang2024,ZanazziChiang2025}: tides raised on the host star by the close-in giant planet can realign the stellar spin with the planet's orbital axis, while tidal coupling between the star and the distant companion is negligible. The mutual orbital inclination can therefore persist after the stellar obliquity has been damped. 

The lower-mass planets HAT-P-11~b ($\lambda \simeq 100^\circ$) and $\pi$~Men~c ($\Phi_{\min}\simeq25^\circ$; excluded from the 21-system statistical sample because of \gaia's bright-star limitations) are both mutually and spin--orbit misaligned, as expected if their low masses make stellar realignment inefficient \citep{WinnEtAl2010, AlbrechtEtAl2012, Lai2012, ZanazziDewberryChiang2024, ZanazziChiang2025}.

If the tidal realignment picture is correct, hot Jupiters around cool stars should be spin--orbit aligned even when mutually misaligned with their outer cold-Jupiter companions. Among the three hot Jupiters in our sample with large
mutual inclinations relative to their outer companions, WASP-81~b ($a/R_\star=6.6$) provides the clearest test. WASP-34~b and WASP-67~b ($a/R_\star=12$--$13$) experience weaker stellar tides and could retain their spin--orbit misalignments. The lower-mass, mutually misaligned planets Kepler-94~b and TOI-5614~b should likewise be less susceptible to stellar realignment. None of these five systems has a measured stellar obliquity.

\subsection{The Puzzle of Large $e$ and Small $i$}

\textbf{Warm Planets.} In our sample, all transiting planets with periods longer
than $5$~d that are not part of compact multiplanet
systems are gas giants. All six have $\Phi_{\min}<15^\circ$. Despite this apparent inner--outer alignment, all six
warm Jupiters have substantial eccentricities, ranging from $e=0.25$ to $0.46$. This combination of eccentricity and apparent alignment, as shown in Figures~\ref{fig:arch} and \ref{fig:ecc}, parallels the stellar-obliquity results of \citet{WangWangBatygin2026} and \citet{EspinozaRetamalEtAl2023}: Eccentric warm Jupiters tend to have low projected
spin--orbit angles. 

All outer companions in our warm-Jupiter sample are also eccentric, with
$e=0.18$--$0.63$. This coplanar yet eccentric architecture is compatible with secular eccentricity excitation within the plane and potentially with coplanar high-eccentricity migration \citep{LiEtAl2014, Petrovich2015CHEM, BhaskarEtAl2026}. 
Although high-eccentricity migration is difficult to
reconcile with the nearby companions found around many
warm Jupiters \citep{HuangWuTriaud2016, WuRiceWang2023}, our transit searches and
transit-timing analyses of \textit{TESS} data reveal
no evidence for additional nearby planets in any of
these six systems.\footnote{The only significant
transit-timing signal, detected for TOI-2537~b
\citep{Heidari2025}, is consistent with perturbations
from the outer companion characterized by our
astrometric analysis.} This contrast raises the possibility that warm Jupiters
with outer cold-Jupiter companions are less likely to
host nearby planets, a hypothesis that requires a larger
sample with quantified companion-detection sensitivities.

The apparent alignment of warm Jupiters may also partly reflect
a survival effect.
Scattering can excite both eccentricities and mutual inclinations,
while subsequent secular interactions can drive inclined warm
Jupiters to sufficiently small pericenters for tidal migration
into the hot-Jupiter population.
The surviving warm Jupiters are therefore preferentially
less inclined, even when their orbits remain eccentric
\citep{EspositoEtAl2026}.

At larger separations, planets must reach higher eccentricities
before tides become effective, allowing a broader range of
mutual inclinations to survive.
\citet{EspositoEtAl2026} predict that such inclined survivors
should be more common beyond $a\sim0.3$~au. Our sample contains only two transiting warm Jupiters beyond $0.3$~au: TOI-2537~b ($a=0.37$~au, $\Phi_{\min}=11^{+6}_{-6}$\,{\rm deg}) and TOI-2180~b ($a=0.83$~au, $\Phi_{\min}=6^{+6}_{-4}$\,{\rm deg}). Both are consistent with inner--outer alignment, but this small sample limits our ability to test the predicted increase in mutual inclinations at larger separations.

\textbf{Compact Multiplanet Systems.} The existence of compact inner configurations essentially excludes a violent dynamical history for the inner planetary systems. Their small observed minimum mutual inclinations relative to the outer cold Jupiters are also consistent with a relatively quiescent dynamical past. WASP-132 \citep{Hord2022} and TOI-1130 \citep{Huang2020} provide useful controls: each contains a hot Jupiter with a smaller planet interior to it, and each has an outer giant whose orientation is consistent with the inner plane. This agrees with the stellar-obliquity study: within its single-star sample, there is no robust evidence for spin--orbit misalignment among compact multiplanet systems \citep{SanchisOjeda2012,Albrecht2013,Wang2018,Zhou2018,
Dai2023,Lubin2023,Rice2023,Radzom2024}, including those containing hot Jupiters with nearby planetary companions \citep{SanchisOjeda2015,Wang2022,Radzom2025}.

Despite their apparent inner--outer alignment with the compact inner systems, the outer giants are not all circular (Figure~\ref{fig:ecc}).
Three of the seven are eccentric: the companions to TOI-1260 ($e = 0.52$), TIC~390586021 ($e=0.48$), and HD~50554 ($e= 0.48$).

These eccentric yet apparently aligned outer giants pose
a new dynamical puzzle: any proposed mechanism must explain
substantial eccentricity excitation while reproducing their
small $\Phi_{\min}$.
Interactions with the gas disk offer a possible route to
eccentricity growth while maintaining low orbital inclinations
\citep{GoldreichSari2003,DuffellChiang2015}, but whether
they can produce the observed eccentricities remains to be established. Scattering starting with near coplanar configurations, as well as resonance sweeping due to perturbation from a farther undetected companion and a dispersing disk can also lead to the eccentric and aligned configuration \citep[e.g.,][]{Nagasawa03,ChatterjeeEtAl2008, EspositoEtAl2026}. One selection effect applies: an inclined outer giant can excite mutual inclinations among the inner planets, reducing the probability that they are all observed to transit \citep{LaiPu2017, BeckerAdams2017}. The observed compact multiplanet sample may therefore preferentially include systems with small mutual inclinations.

The Solar System's broad architecture --- flat inner planets
accompanied by nearly coplanar outer giants --- thus appears
typical in the limited sense of orbital alignment. Jupiter analogs that combine low eccentricities with low
mutual inclinations, however, may belong to a rarer population.

\subsection{The Naked-Eye Systems}

Some of the brightest nearby planet hosts have among the longest
and most precise radial-velocity records, yet their brightness
makes them challenging targets for \gaia\ astrometry.
Given the uncertain calibration of astrometric errors at $G<6$,
we exclude hosts brighter than this limit from our statistical
sample.
Three such systems nevertheless warrant discussion because their
well-characterized planetary architectures offer useful tests
of the dynamical interpretations developed above.

\paragraph{$\pi$~Men.}
Our independent \texttt{Octofitter} fit agrees with the \gaia\ DR4
catalog orbit: both place a $11\,M_{\rm J}$
outer planet~b at an inclination of $62^\circ$,
corresponding to an offset of $28^\circ$ from edge-on.
This offset is smaller than the approximately $40^\circ$ inferred
from earlier Hipparcos--\gaia\ astrometry
\citep{Xuan2020,DeRosaEtAl2020}. 
Interestingly, the corresponding $\Phi_{\min}\simeq25^\circ$ is numerically close
to the measured stellar obliquity of planet~c,
$\psi_c=26.9^\circ$ \citep{KunovacHodzicEtAl2021}

The large scaled separation of planet~c,
$a/R_p\simeq770$, does not by itself exclude tidal migration.
A small planet-to-star mass ratio, combined with sufficiently
efficient planetary tidal dissipation, can permit circularization
at much larger $a/R_p$ than that inferred for gas giants
\citep{WangWang2026}.

$\pi$~Men has a hierarchical architecture comprising
a close-in transiting small planet, an intermediate eccentric companion
($P=125$~d, $e=0.22$; Hatzes et al. 2022),
and an outer giant ($P\simeq2090$~d, $e\simeq0.64$, $\Phi_{\min}\simeq25^\circ$). 
Such architectures make secular chaos a promising migration
route to excite the
innermost orbit and enable tidal migration
\citep{PetrovichDeibertWu2019}.

\paragraph{55 Cnc.}
55~Cnc hosts the transiting ultra-short-period planet~e
($P=0.74$~d), three intermediate planets with periods of $15$, $44$, and $261$~d, and the outer giant~d, which 
our joint RV-\gaia\ analysis gives
$P_d\simeq14$~yr, $e_d\simeq0.08$,
$M_d\simeq4.1\,M_{\rm J}$, and
$i_d\simeq59^\circ$.
This inclination agrees with the earlier  Hubble
astrometric estimate of $53^\circ\pm6.8^\circ$
\citep{McArthurEtAl2004, NelsonEtAl2014}.
Combined with the transiting planet's inclination,
$i_e=84^\circ$, it implies a minimum mutual inclination
of approximately $25^\circ$.
This is qualitatively consistent with the larger mutual
inclinations observed among the ultra-short-period planets
\citep{DaiMasudaWinn2018}.
The minimum mutual inclination is also numerically close to
the inferred stellar obliquity of planet~e,
$\psi_e=23^{+14}_{-12}\,{\rm deg}$
\citep{ZhaoEtAl2023}.  

Like $\pi$~Men c, 55~Cnc~e carries much less orbital angular momentum
than the more massive outer planets, even a modest transfer
of angular momentum deficit (AMD) to its orbit can easily excite
substantial eccentricity and inclination.
Tidal dissipation can then shrink and circularize its orbit
while allowing a substantial mutual inclination to persist \citep{HansenZink2015, PuLai2019}.

Although $\pi$~Men \citep{HatzesEtAl2022} and 55~Cnc \citep{NelsonEtAl2014} contain multiple
planets in the inner system, each hosts only one hot transiting planet, widely
separated from its nearest known planetary companion. Their wide orbital spacing is  compatible with tidal migration of the innermost planet, and both systems therefore fall within our ``hot-single'' category.

\paragraph{HD~219134.}
HD~219134 hosts a compact system of five low-mass inner planets \citep{Motalebi2015,Vogt2015}, whose two innermost members, the super-Earths b and c, both transit with periods of $3.09$ and $6.76$~d, respectively \citep{GillonEtAl2017HD219134}.
The outer planet~h, with a minimum mass of approximately
$0.3\,M_{\rm J}$ and an orbital period of
$2100$--$2250$~d, would produce an astrometric signature
of approximately $0.17$~mas if its orbit were edge-on.
This is comparable to the per-transit uncertainty adopted
for a star as bright as HD~219134 ($G=5.2$).
Once realistic bright-star uncertainties are included, our
fit provides only a marginal astrometric detection and no
reliable inclination constraint.
Its compact inner architecture nevertheless makes the system
a useful test of our interpretation: if compact systems
preferentially preserve low mutual inclinations, planet~h
should also lie close to the plane of the inner planets.

\section{Summary}

We use \textit{Gaia} DR4 epoch astrometry, combined with radial-velocity measurements where available, to constrain inner--outer orbital alignment in
 21 systems with confirmed transiting inner planets. Our central finding is:

\medskip
\noindent\fbox{%
\begin{minipage}{\dimexpr\linewidth-2\fboxsep-2\fboxrule\relax}
Within this sample, large mutual inclinations relative to
their cold-Jupiter companions are detected \textit{only} among
\textit{hot singles} (short-period planets that are not part of compact multiplanet systems), while warm planets and compact multiplanet systems are consistent with coplanarity with their outer companions, mirroring the broad pattern found in stellar-obliquity studies.

\medskip
 More strikingly, these mutually inclined hot singles and spin--orbit-misaligned planets are confined to the \textit{same} narrow range of delivery pericenters --- $2.2$--$4.1$ tidal radii --- consistent with an inner limit set by tidal disruption of gas giants with dense cores and an outer limit set by efficient delivery through dynamical tides. The recurrence of both characteristic boundaries of high-eccentricity migration in two distinct geometric observables provides strong evidence that the mutually inclined and spin--orbit-misaligned populations share a common high-\textit{e} origin.  
\end{minipage}%
}
\medskip

We highlight several additional points:

\begin{itemize}

\item \textit{Evidence for tidal realignment.}
It has long been debated whether the low stellar obliquities
of cool-star hot Jupiters reflect tidal realignment or
dynamically quiescent histories of cool-star planetary systems.
The large mutual inclinations detected in three cool-star
hot-Jupiter systems in our sample (WASP-81, WASP-34,
and WASP-67) provide indirect support for tidal realignment:
stellar tides can damp spin--orbit misalignment while
leaving the mutual orbital tilt largely intact. 
Measurements showing low stellar obliquities in these
systems, especially WASP-81~b ($a/R_\star\simeq6.6$),
would directly support this interpretation.

\item \textit{Coexistence of large $e$ and small $i$.}
Eccentric outer giants in warm-Jupiter systems, and especially
in compact multiplanet systems, pose a dynamical challenge:
their histories must explain substantial eccentricity excitation
while preserving apparent alignment with the inner planetary plane.

\item \textit{Missing nearby companions in our warm-Jupiter sample.}
Although at least $50-70\%$ warm Jupiters reside in compact
multiplanet systems, our transit searches and transit-timing
analyses of \textit{TESS} data reveal no evidence for additional
nearby planets in any of our six warm-Jupiter systems.
This motivates testing whether warm Jupiters with outer
cold-Jupiter companions are less likely to host nearby planets.

\item \textit{$\pi$~Men and 55~Cnc provide complementary examples.}
Our fits for $\pi$~Men and 55~Cnc also indicate large mutual
inclinations between their close-in transiting planets
and outer giant companions.
Both systems are excluded from the statistical sample
because of \gaia's bright-star limitations.
Their innermost planets are widely separated from their
nearest known companions,  supporting an
association between large mutual inclinations and the tidal migration of isolated close-in planets.

\item \textit{The delivery boundary favors dynamical tides.}
The outer boundary fitted to the spin--orbit-misaligned
sample (Figure~\ref{fig:xq}), also closely traced by the mutually inclined
population, is well described by
$r_{\rm peri,init}/R_p\simeq4.1(M_p/M_\star)^{-0.34\pm 0.05}$. 
The freely fitted slope and the inferred
delivery pericenter are remarkably
close to the $-1/3$ tidal-radius scaling and the
$\sim4\,r_{\rm tide}$ threshold predicted for the onset of chaotic (diffusive) dynamical tides in gas-giant models \citep{Wu2018,VickEtAl2019}. An equilibrium-tide circularization model with an effective $Q'_p$ remains viable if $Q'_p\propto(M_p/M_\star)^{7/6}$ under the adopted scalings.

\item \textit{Tidal disruption of gas giants with dense cores.}
The observed inner boundary shared by the spin--orbit-misaligned
and mutually inclined populations, at
$r_{\rm peri,init}\simeq2.2\,r_{\rm tide}$, lies inside
the $\sim2.7\,r_{\rm tide}$ exclusion zone predicted
for coreless giants (Guillochon et al. 2011), but is
compatible with tidal-disruption models that include
dense cores \citep{FanLiu2026}.

\end{itemize}

\begin{acknowledgments}

We thank the \textit{Gaia} team for decades of dedicated
work that has made this unique survey a success.
S.W. also thanks Cristobal Petrovich, Xian-Yu Wang,
Bonan Pu, and Jessica Ranshaw for helpful discussions.

We were supported in part by the NASA Exoplanets Research Program NNH23ZDA001N-XRP (Grant No. 80NSSC24K0153), the NASA TESS General Investigator Program, Cycle 7, NNNH23ZDA001N-TESS (Grant No. 80NSSC25K7912), and the Heising-Simons Foundation (Grant No. 2023-4050). S.W. also acknowledges support through grant JWST-GO-09025.010-A, provided by NASA via the Space Telescope Science Institute under the JWST General Observers Program \#9025, and gratefully acknowledges support from the John and A-Lan Reynolds Faculty Research Fund. G. Li thanks the support of the Visiting Miller Professorship, funded by the Miller Institute at UC Berkeley.

We used Anthropic's Claude Science and Claude
(Opus~5.5 and Fable~5.2) to assist with data collection,
code development, and data analysis.
We also used OpenAI's ChatGPT-6 Astra for literature
checks and grammar correction.
These tools were used under author supervision.
The authors take full responsibility for all analyses,
results, and content of this work.

\end{acknowledgments}

\facilities{Gaia, Exoplanet Archive,
Keck:I (HIRES), Lick Observatory (Hamilton), APF (Levy),
WIYN (NEID), HET (HRS), OHP:1.93m (ELODIE, SOPHIE),
TNG (HARPS-N), Euler1.2m (CORALIE), ESO:3.6m (HARPS),
VLT (ESPRESSO), Max Planck:2.2m (FEROS), CTIO:1.5m (CHIRON),
MINERVA-Australis, LCOGT (NRES)}

\software{Octofitter \citep{Thompson2023}, Pigeons \citep{Surjanovic2023},
\texttt{gaiamock} \citep{ElBadry2024}, \texttt{astropy}
\citep{2013A&A...558A..33A,2018AJ....156..123A,2022ApJ...935..167A},
\texttt{astroquery} \citep{2019AJ....157...98G}, \texttt{numpy}
\citep{2020Natur.585..357H}, \texttt{scipy} \citep{2020NatMe..17..261V},
\texttt{pandas} \citep{McKinney2010}, \texttt{matplotlib}
\citep{2007CSE.....9...90H}, Julia (1.13.4), PlanetOrbits (1.1.0),
\texttt{gaia\_companions}}

\bibliographystyle{aasjournalv7}
\bibliography{references}

\end{document}